\documentclass[conference,9pt]{IEEEtran}
\IEEEoverridecommandlockouts
\usepackage{cite}
\usepackage{amsmath,amssymb,amsfonts}
\usepackage{algorithmic}
\usepackage{graphicx}
\usepackage{textcomp}
\usepackage{xcolor}
\usepackage{booktabs}
\usepackage{multirow}
\usepackage{array}
\usepackage{enumitem}
\usepackage{pifont}
\usepackage[hidelinks]{hyperref}
\usepackage[font=footnotesize,labelsep=period]{caption}
\def\BibTeX{{\rm B\kern-.05em{\sc i\kern-.025em b}\kern-.08em
    T\kern-.1667em\lower.7ex\hbox{E}\kern-.125emX}}

\newcommand{\nr}[1]{{\color{black}#1}}
\usepackage[svgnames]{xcolor}
\newcommand{\cw}[1]{{\color{black}#1}}

\setlist[itemize]{leftmargin=*,itemsep=1pt,topsep=2pt}
\newcolumntype{L}[1]{>{\raggedright\arraybackslash}p{#1}}

\begin{document}

\title{\vspace{-0.25em}MxGemmini: Hardware-Software Co-design of Fused Multi-Format Microscaling for Mixed-Precision LLMs\vspace{-0.25em}}

\author{\IEEEauthorblockN{\fontsize{10}{13.5}\selectfont
Nicolas Rakela*, Man Shi*, Chloe Wong*, Ruohan Richard Yan*,
Hansung Kim*,\\
Agustin Coppari Hollman*, Jack Burd*, Coleman Hooper*,
Yakun Sophia Shao*\\[2pt]
\fontsize{10}{12}\selectfont
\textit{*University of California, Berkeley}\\
nicorakela@berkeley.edu}}


\IEEEaftertitletext{\vspace{-0.75\baselineskip}}
\maketitle

\begin{abstract}

Microscaling floating-point (MXFP) quantization enables efficient LLM inference, but it remains challenging to (1) support multiple formats efficiently in hardware, and (2) evaluate their system-level trade-offs. We present MxGemmini, an open-source MX accelerator generator for hardware--software co-design of mixed-precision LLM inference. MxGemmini features a fused, configurable processing element (PE) supporting all 25 MXFP4/6/8 format pairings through shared arithmetic, with runtime format selection and optional lookup-table (LUT) projection to improve higher-precision throughput. Per-instruction precision state enables format and LUT configuration changes without pipeline drains. MxGemmini integrates bit-exact LLM evaluation, ASIC area and power, and cycle-accurate RISC-V SoC simulation in one flow. In 16\,nm, the fused PE reduces area by 1.8--6.4$\times$ compared with per-pair datapaths. Across three LLMs, mixed-precision inference runs at 95--97\% of ideal speedup and 2.0--2.7$\times$ the energy efficiency of uniform MXFP8. Further hardware-aware optimizations improve area efficiency by up to 1.56$\times$ through LUT projection, and reduce perplexity by up to 19\% at equal energy through energy-aware precision allocation and configurable requantization scale formats. 
\end{abstract}



\section{Introduction}

Large language models (LLMs) place substantial demands on memory capacity, bandwidth, and computational throughput \cite{touvron2023llama2,dubey2024llama3}.
Quantization reduces these costs by representing weights and activations with fewer bits, but variations in numerical range and quantization sensitivity across model components make
uniform low-precision formats challenging
\cite{xiao2023smoothquant}. Mixed-precision approaches address this by retaining higher
precision for sensitive components while using lower precision elsewhere to improve hardware efficiency \cite{yao2021hawqv3}. Microscaling (MX) quantization further enables low-precision inference by assigning a shared scale factor to each 32-element
block, adapting the quantization range locally \cite{ocp2023mx,rouhani2023mx}. MX formats have gained adoption in commercial accelerators, including NVIDIA Blackwell, AMD Instinct GPUs, and OpenAI's Jalape\~{n}o \cite{nvidia2025nvfp4,amd2025cdna4,ho2026jalapeno}.


Mixed-precision MX inference raises two hardware problems. 
\nr{First, supporting multiple MX formats and activation-weight pairings requires a choice between dedicated and shared datapaths. Having dedicated, format-specific datapaths increases area and leaves hardware idle when unused \cite{hooper2025fgmpfinegrainedmixedprecisionweight}. Conversely, using shared wider arithmetic for all formats forfeits the throughput and energy gains of narrower formats.} 
Prior MX accelerators have built specialized dot-product units and tensor cores for fixed format sets \cite{islamoglu2025mxdotp,zhao2027mxlike}, but efficiently supporting diverse formats within a shared datapath remains challenging. 

Second, \cw{fine-grained mixed-precision policies must balance the accuracy benefits of flexible precision allocation against the runtime overhead of format switching.} Methods such as HAQ, HAWQ-V3, and MicroMix \cite{wang2019haq,yao2021hawqv3,liu2026micromix} vary precision across layers, tiles, and operands, \cw{potentially requiring multiple format transitions within a single matrix multiplication.
In conventional systolic arrays \cite{jouppi2017tpu}
with globally configured datatypes, switching formats requires draining the pipeline before a new configuration takes effect. Fine-grained policies therefore incur repeated pipeline-drain overhead, which may negate the expected throughput and energy-efficiency gains. Thus, realizing the benefits of mixed-precision quantization requires accounting for hardware costs, memory traffic, and format-switching overhead.}

\begin{figure}
    \centering
    \includegraphics[width=1\linewidth]{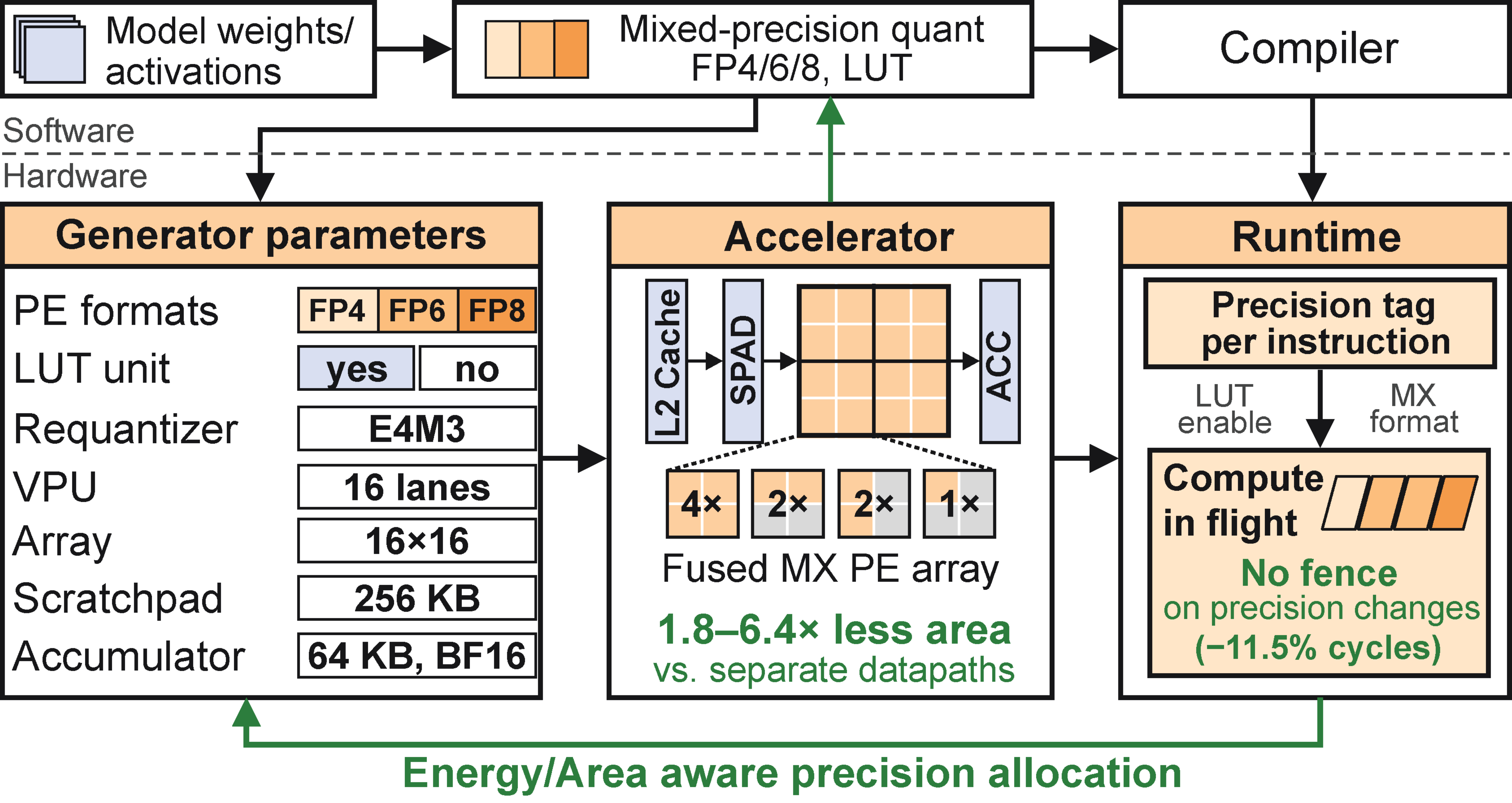}
    \caption{MxGemmini generates multi-format MX systolic accelerators from parameters set by the quantized model. The fused PE array needs 1.8--6.4$\times$ less area than per-format arrays, per-instruction precision tags remove the pipeline drain at each format change (11.5\% fewer cycles) and measured energy, area, performance and accuracy guide the next design point.}
    \label{fig:overview}
    \vspace{-1.5 em}
\end{figure}

\cw{To address these challenges, we present MxGemmini, an open-source generator for multi-format MX systolic accelerators built on Gemmini \cite{genc2021gemmini}. For the first problem, MxGemmini uses a fused processing element (PE) supporting MXFP4/6/8 and their activation--weight pairings through shared arithmetic, avoiding datapath replication while enabling MXFP4 to achieve up to $4\times$ the throughput of MXFP6 and MXFP8. }
\cw{To balance the area savings with MXFP6 and MXFP8 throughput, MxGemmini offers optional lookup-table (LUT) projection, approximating MXFP8 operands using four-bit indices to achieve lower-precision throughput with limited accuracy loss. To address the second challenge, MxGemmini carries precision and LUT configuration with each instruction rather than configuring the array globally, allowing format changes without pipeline drains. 
For full-stack evaluation, MxGemmini combines bit-exact PyTorch evaluation, a parameterizable MLIR compiler
\cite{lattner2021mlir}, and generated accelerators in Chipyard SoCs \cite{amid2020chipyard} with CPU or GPU frontends. Each design is evaluated using cycle-accurate FireSim simulation \cite{karandikar2018firesim} and ASIC area and power estimates. This integrated flow enables efficient hardware--software co-design of mixed-precision quantization policies, connecting model accuracy, hardware cost, and system-level performance.}

In brief, our contributions are:
\begin{enumerate}[leftmargin=*,itemsep=1pt]
  \item \textbf{A fused multi-format MX PE template.} \cw{We support} any subset of the five MXFP formats and all \cw{25 activation-weight pairings} at 1, 2 or 4 MACs per cycle. On a fused 16$\times$16 array, each PE requires \textbf{1.8--6.4$\times$ less area} than separate, per-pair datapaths, with at most 5\% more energy per operation. \item \textbf{Stall-free MX precision and LUT configuration.} \cw{We introduce} a systolic array architecture with per-instruction precision state and an accumulator layout shared across all format pairs, which removes the drain at each format or LUT projection change, \cw{reducing mixed-precision linear layer iteration time by 11.5\%.}
  \item \textbf{Hardware-aware precision exploration across three LLMs.} We develop an integrated flow to efficiently evaluate quantization policies against accelerator configurations, exposing accuracy--hardware trade-offs to guide architectural design choices. Three case studies demonstrate these capabilities: (1) as a baseline, MicroMix runs at 95--97\% of its ideal speedup with 2.0--2.7$\times$ the energy efficiency of MXFP8. Refining this policy with hardware costs in view, (2) LUT-projected MXFP8 weights reach up to 1.56$\times$ Micromix's area efficiency, and (3) configurable requantization lowers perplexity over MicroMix by up to 19\% at equal energy. 
\end{enumerate}
 
\section{Background and Related Work}
\label{sec:bg}

\cw{MX quantization offers multiple precision formats to reduce memory and compute costs while preserving model accuracy. However, actually realizing these benefits in hardware requires efficient multi-format arithmetic, low-overhead precision switching, and hardware-aware format selection.
This section reviews MX formats, precision sensitivity in LLMs, and existing accelerator designs, demonstrating the need for efficient hardware--software co-design to fully leverage mixed-precision MX inference.}

\subsection{Microscaling Formats}
Microscaling (MX) quantization \cite{ocp2023mx} partitions a tensor into contiguous blocks of $k{=}32$ elements, each sharing an 8-bit exponent scale (E8M0) and storing its elements in a narrower format. The OCP specification defines MXFP8 (E4M3/E5M2), MXFP6 (E3M2/E2M3), MXFP4. (E2M1) or MXINT8. For blocks $A$ and $B$ with scales $s_A$, $s_B$ and elements $\hat a_i$, $\hat b_i$, $\langle A, B \rangle = s_A \, s_B \sum_{i=1}^{k} \hat a_i \, \hat b_i$, \cw{keeping the} inner multiply-accumulate loop in low precision \cw{and applying shared scaling at block boundaries}. \cw{Amortizing the shared scale over 32 elements yields a storage cost of $b+0.25$ bits per element, where $b$ is the element width (e.g 4.25 bits for MXFP4).}

\subsection{Precision Sensitivity in LLM Inference}
\cw{Uniform MX quantization cannot fully exploit the accuracy–efficiency trade-offs offered by different precision formats.}. Quantization sensitivity varies across layers, operands, and blocks, while activation outliers are often concentrated in a small fraction of channels. \cite{xiao2023smoothquant,lin2024awq,kim2024squeezellm}. Consequently, uniform precision either (1) wastes bits on less sensitive data, or (2) degrades accuracy on sensitive regions to benefit hardware. Mixed-precision approaches address this through selective precision allocation, but their hardware benefits depend on format-specific costs and the granularity of precision switching \cite{wang2019haq,yao2021hawqv3,liu2026micromix}. Furthermore, requantizing layer outputs determines the precision and range of subsequent MX matrix-multiplication inputs, making both element and
shared-scale representations important for downstream accuracy and hardware efficiency
\cite{dai2021vsquant,liu2026micromix}.
Together, these properties motivate hardware that supports flexible precision allocation and configurable requantization with low switching overhead.

 
\subsection{Accelerator Generators and MX Hardware}


Efficient mixed-precision MX execution faces three challenges: (1) supporting multiple formats with minimal area overhead, (2) switching precision
at runtime with minimal latency, and (3) selecting activation and weight precisions at different granularities based on hardware costs.

\textbf{Area-efficient multi-format support.} \cw{General-purpose accelerator generators, including NVDLA \cite{nvdla}, VTA \cite{moreau2019vta},
FINN \cite{umuroglu2017finn}, Gemmini \cite{genc2021gemmini}, and
Stellar \cite{genc2024stellar}, provide configurable hardware templates and software integration, but lack native MXFP support. Specialized designs introduce MX dot-product units
\cite{islamoglu2025mxdotp}. Cuyckens et al.\ \cite{Cuyckens_2025} implement shared arithmetic supporting multiple MX formats, but restrict activations and weights to the
same format. Zhao et al.\ \cite{zhao2027mxlike} support asymmetric activation--weight formats through hardware-specialized configurations. Supporting asymmetric format combinations within a
shared datapath, while preserving low-precision throughput and minimizing area overhead, remains a key design challenge
\cite{hooper2025fgmpfinegrainedmixedprecisionweight}.} 

\textbf{Switching precision efficiently.} \cw{Supporting multiple formats does not necessarily enable efficient transitions between them at runtime. Voyager \cite{prabhu2025voyager} supports runtime datatype selection, but its demonstrated MX support is limited to MXINT8. Zhao et al.\ \cite{zhao2027mxlike} support asymmetric activation--weight formats, but these are fixed at hardware generation rather than selectable at runtime. Such limitations constrain the execution of fine-grained mixed-precision policies \cite{wang2019haq,yao2021hawqv3,liu2026micromix}, where successive operations may require different formats.}

\begin{figure}[t]
    \centering
    \includegraphics[width=\linewidth]{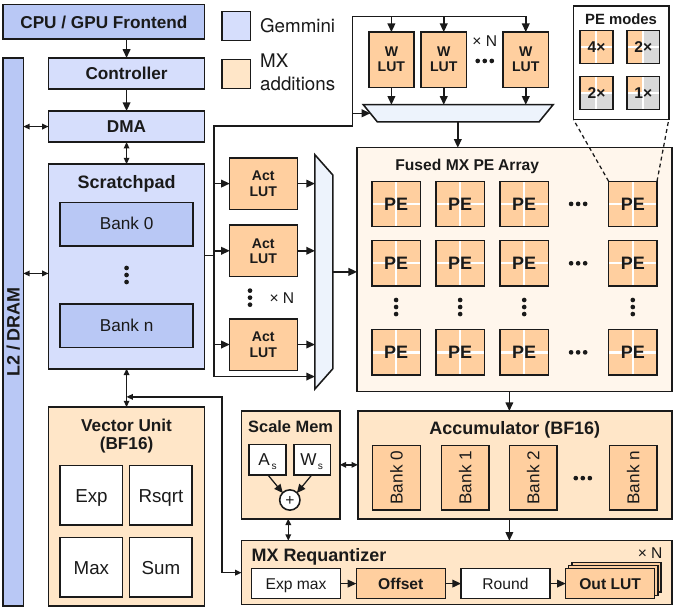}
    \caption{MxGemmini architecture template inside the SoC. Orange blocks are MX additions to the Gemmini baseline (blue). The PE array supports concurrent instructions in flight with different data types and throughput. }
    \label{fig:arch}
    \vspace{-1.25em}
\end{figure}

\textbf{Hardware-aware precision selection.} \cw{Mixed-precision methods such as HAQ \cite{wang2019haq} and HAWQ-V3 \cite{yao2021hawqv3} incorporate hardware costs into precision allocation, while MicroMix
\cite{liu2026micromix} co-designs activation-sensitive MX quantization with mixed-precision GPU GEMM kernels. However, hardware-efficient precision allocation requires accounting for format-specific arithmetic costs, memory traffic, and switching overhead, which vary across accelerator architectures \cite{wang2019haq}. Ignoring these costs can lead to precision choices that preserve model accuracy but fail to realize the potential hardware efficiency gains. Evaluating precision policies across configurable MX accelerators therefore requires integrating model-level accuracy evaluation with hardware cost
and system-level performance analysis.}

\section{The MxGemmini System}
\label{sec:gen}

MxGemmini is an MXFP accelerator generator built on Gemmini \cite{genc2021gemmini}. It produces MX-capable systolic accelerators whose parameterization and SoC integration enable hardware/software co-design for low-precision LLM inference. We describe the Gemmini baseline (blue in Fig.~\ref{fig:arch}) first, then the MX additions (orange) at the PE and accelerator levels. 

\subsection{Gemmini Baseline}
\label{sec:gemmini}

Gemmini is a Chisel \cite{bachrach2012chisel} generator for DNN accelerators integrated into Chipyard SoCs \cite{amid2020chipyard}. A host core issues commands to a controller that orchestrates data movement and computation, a DMA engine moves tiles between L2/DRAM and a banked scratchpad, and a 2D PE-array performs matrix multiplication in a weight- or output-stationary dataflow. Gemmini parametrizes the array dimensions, dataflow, memories, and datatypes, but each generated array uses a single fixed datatype. MxGemmini retains Gemmini's DMA, scratchpad, and base ISA, replaces the PE array with an MX datapath, and adapts the accumulator memory to its MX output layout. It adds a per-block scale factor unit, LUT projection on the operand path and LUT-index requantization on the output path, per-instruction format selection, and a general purpose vector unit.


\subsection{Fused MX PE}

\begin{figure}
    \centering
    \includegraphics[width=1\linewidth]{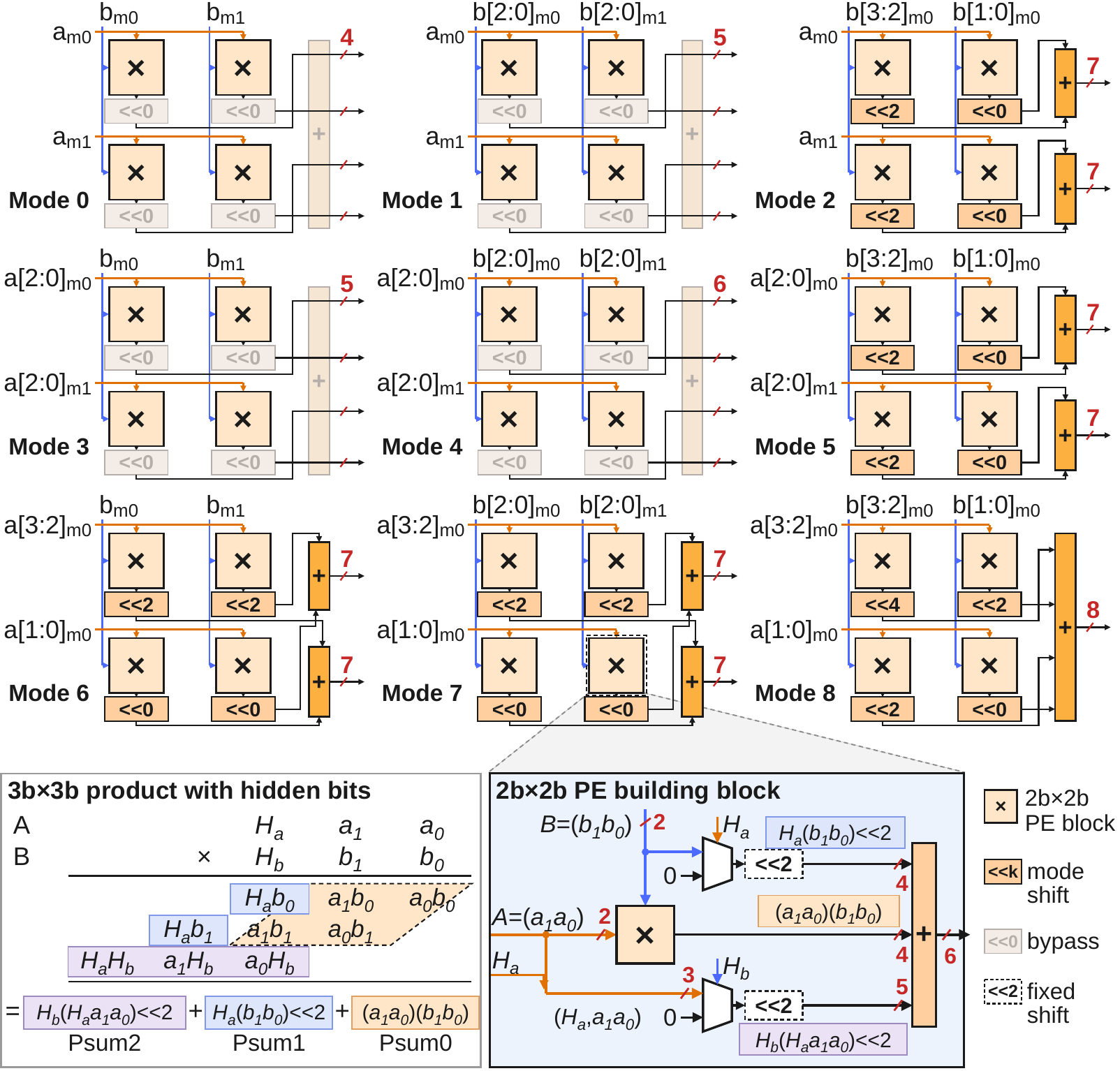}
    \caption{Mantissa multiplier modes across Table~\ref{tab:modes}. All nine modes reuse four 2b$\times$2b PE building blocks (lower right), differing only in the mode shifts and adders used to combine their products. In each 2b$\times$2b block, the hidden bits $H_a$ and $H_b$ extend the product to 3b$\times$3b through two fixed $\ll$2 partial sums.}
    \label{fig:pe-modes}
    \vspace{-1em}
\end{figure}

\begin{figure}[t]
    \centering
    \includegraphics[width=\linewidth]{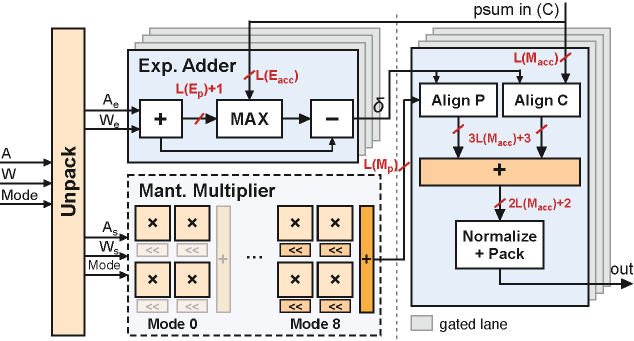}
    \caption{Fused MX PE. \textit{Unpack} splits each operand into an exponent ($A_e$, $W_e$) and a significand ($A_s$, $W_s$). The product stage adds exponents and multiplies significands in one of nine modes (Fig.~\ref{fig:pe-modes}). The accumulation stage aligns each product with its partial sum, adds them, and normalizes the result. Inactive multiplier lanes are gated (grey).}
    \label{fig:pe-arch}
    \vspace{-0.5em}
\end{figure}

The MX PE is a Chisel generator that produces precision-configurable MXFP MAC datapaths from a  small set of parameters. At elaboration, it accepts independently selected subsets of MXFP formats for activations and weights, and generates only the hardware those subsets require. At runtime, each instruction selects an activation–weight format pair from the configured set, allowing one PE to support every enabled pair. Figure~\ref{fig:pe-arch} shows the resulting datapath: a product stage multiplies the operands, followed by an accumulation stage that adds each product to the incoming partial sum.

\textbf{Mode-based abstraction} The product stage uses the instruction’s formats to unpack each operand into an exponent and a significand, including the hidden bit. MXFP formats have one to three mantissa bits, giving significands of 2 bits for E2M1, 3 bits for E3M2 and E5M2, and 4 bits for E2M3 and E4M3. Rather than provide a separate multiplier for every format pair, the PE identifies each operation by its pair of significand widths, called its mode. Let \(i_a,i_w \in \{0,1,2\}\) index the 2-, 3-, and 4-bit widths; then \(\mathrm{mode}=3i_a+i_w\), yielding nine shapes from \(2\text{-bit}\times2\text{-bit}\) to \(4\text{-bit}\times4\text{-bit}\) (Fig.~\ref{fig:pe-modes}). Each mode determines the number of products formed per cycle (Table~\ref{tab:modes}), and therefore the MACs/cycle throughput of the PE.

\textbf{Multi-format mantissa-multiplier:} The nine mode shapes are implemented on a shared mantissa-multiplier substrate comprising four identical 2b$\times$2b PE blocks (Fig.~\ref{fig:pe-modes}, bottom). Each block multiplies two 2-bit operands in its core and extends to 3b$\times$3b multiplication using operand hidden bits \(H_a\) and \(H_b\). Each hidden bit adds an extra partial product, selected by a mux and shifted left by two using fixed wiring. A 3-bit significand places its hidden bit on \(H\), while 2-bit significands and 2-bit slices of a 4-bit significand set \(H=0\). Mode-dependent shifts and up to two adders then combine the block outputs into the required products (Fig.~\ref{fig:pe-modes}, top). In four-product modes, the shifts are \(\{\ll0\}\) and the adders are bypassed, so each block produces an independent product. In two-product modes, the 4-bit operand is split into 2-bit slices across two blocks, and \(\{\ll2,\ll0\}\) shifts and one adder per pair reconstruct two 7-bit products. In mode~8, shifts \(\{\ll4,\ll2,\ll2,\ll0\}\) and one adder combine all four blocks into a single 8-bit product.

\label{sec:pe}

\begin{table}[t]
\centering
\footnotesize
\setlength{\tabcolsep}{4pt}
\begin{tabular}{@{}lccc@{}}
\toprule
Act \textbackslash\ Wei & E2M1 & E3M2, E5M2 & E2M3, E4M3 \\
\midrule
E2M1       & 2$\times$2 $\rightarrow$ 4$\times$4b & 2$\times$3 $\rightarrow$ 4$\times$5b & 2$\times$4 $\rightarrow$ 2$\times$7b \\
E3M2, E5M2 & 3$\times$2 $\rightarrow$ 4$\times$5b & 3$\times$3 $\rightarrow$ 4$\times$6b & 3$\times$4 $\rightarrow$ 2$\times$7b \\
E2M3, E4M3 & 4$\times$2 $\rightarrow$ 2$\times$7b & 4$\times$3 $\rightarrow$ 2$\times$7b & 4$\times$4 $\rightarrow$ 1$\times$8b \\
\bottomrule
\end{tabular}
\caption{PE multiplier modes by activation and weight format. Each cell uses the notation $a\times w \rightarrow n\times p\mathrm{b}$, where $a$ and $w$ are the activation and weight significand widths (including hidden bits), and $n$ products of $p$ bits are computed per PE per cycle. Each product is accumulated using the configured precision $(E_{\mathrm{acc}},M_{\mathrm{acc}})$, with outputs stored as BF16.}
\label{tab:modes}
\vspace{-1.5em}
\end{table}

\textbf{Exponent adder and partial sum accumulator:} In parallel with multiplication, an exponent adder sums \(A_e\) and \(W_e\) to form the product exponent. Each product exits the stage in product format \((E_p,M_p)\), while the running sum uses accumulator format \((E_{acc},M_{acc})\). These are independent \(\mathrm{Custom}(E,M)\) generator parameters that set the datapath widths shown in red. Unless specified otherwise, all designs in this paper use BF16 products and BF16 accumulation. MAX selects the larger of the product and partial-sum exponents as the alignment anchor, and a subtractor computes the shift \(\delta\). Each product then enters one of four accumulation lanes with partial sum(s) \(C\) from the previous MX PE. Align~P and Align~C shift both values to the anchor, the adder combines them, and a final normalization step rounds the result to the accumulator format before forwarding the updated partial sum(s). When the active mode in the MX PE produces less than four results per cycle, the unused lanes are gated (grey in Fig.~\ref{fig:pe-arch}).




\subsection{LUT Projection Unit}

For an \(N\times N\) array, MX PE throughput is \(4N^2\), \(2N^2\), or \(N^2\) MACs per cycle when both significands are at most 3 bits, one is 4 bits, or both are 4 bits, respectively. MXFP6/8 improve accuracy over MXFP4, they use more memory and can deliver up to \(4\times\) fewer MACs per cycle. Additionally, MXFP6 has a non-power-of-two width that underutilizes memory bandwidth, and running it on an FP8 datapath forfeits the gains of a narrower format. 

\begin{figure}
    \centering
    \includegraphics[width=1\linewidth]{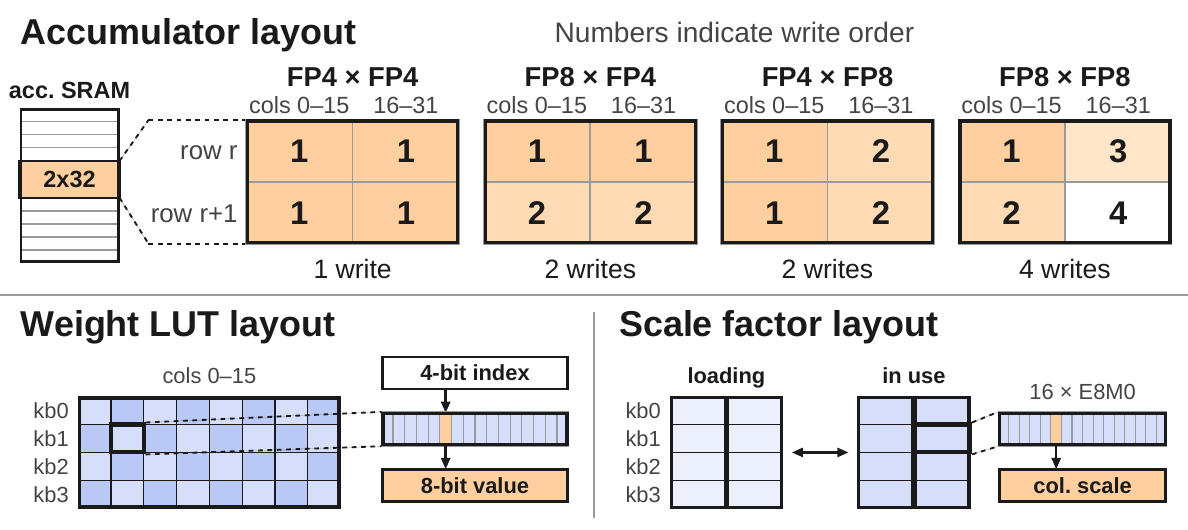}
    \caption{Top: one accumulator entry holds a 2$\times$32 output block for every format pair and is filled in 1, 2 or 4 writes. Bottom: Weight LUTs shared across one K-block on the reduction dimension and two weight-columns. This sharing pattern can be changed at runtime.}
    \label{fig:acc_lut_sf}
    \vspace{-1em}
\end{figure}

To address this issue, MxGemmini's LUT projection stores FP6 and FP8 operands as 4-bit indices into 16-entry codebooks and up-projects them on the array input, so they keep 4-bit storage and the four-lane throughput at the cost of numerical representability. Since decoded E4M3 and E2M3 values still have 4-bit significands, enabling the LUTs at elaboration adds three standard \(4\text{b}\times4\text{b}\) mantissa multipliers per PE. Because PE multipliers occupy significantly less area than adders, this remains area-efficient. Codebooks can be fitted offline or at runtime and shared along the reduction dimension (Fig.~\ref{fig:acc_lut_sf}). LUT entries are loaded from memory and refreshed at a runtime-specified frequency. Each instruction carries its LUT configuration with its format, allowing LUTs to be enabled, disabled, or reloaded between K-blocks without fences or a pipeline drain (Fig.~\ref{fig:scheduling}).

\subsection{Accumulator memory and scale factor unit}
Since the each PE-array column produces one, two, or four results per cycle, MxGemmini uses a common accumulator layout across formats. Each SRAM entry stores a \(2\times32\) output BF16 block (Fig.~\ref{fig:acc_lut_sf}, top). At 4$\times$ PE-array throughput, the block fills in one write; at 2$\times$ in two, and at 1$\times$ in four. This layout places results at the same addresses in every mode, so downstream units need not know which mode produced them. 

The array reduces each K-block without applying its MX scales, so its outputs are unscaled BF16 partial sums. As each K-block’s results enter the accumulator, the scale-factor unit reads the corresponding activation-row and weight-column scales and multiplies each partial sum by their product \(s_a\ s_w\). For E8M0 scales, this reduces to adding the scale exponents to the BF16 exponent. The accumulator then adds each scaled partial sum to the running BF16 result. Scale memory is double-buffered: while one buffer serves K-blocks in flight, the other loads the next scales, preventing stalls at K-block boundaries (Fig.~\ref{fig:acc_lut_sf}, bottom right).


\subsection{Requantizer and Vector Unit}
The requantizer converts each 32-element BF16 block back to MX on the accelerator. A max tree derives the shared scale; each element is then scaled, rounded, then either saturated to the output format selected for that store, or mapped to the nearest 4-bit codebook index for LUT formats. MxGemmini allows the scale factor precision to vary at runtime, bringing the mixed precision argument to the scale factor as well. The requantizer can read blocks directly from the scratchpad, the vector unit, or it can directly quantize array outputs. 

Finally, the BF16 vector unit handles non-GEMM operations such as softmax and SwiGLU. It reads from and writes to the scratchpad and can optionally chain operations with the requantizer.


\section{Hardware Evaluation}
\label{sec:eval}

\begin{figure*}
    \centering
    \includegraphics[width=1\linewidth]{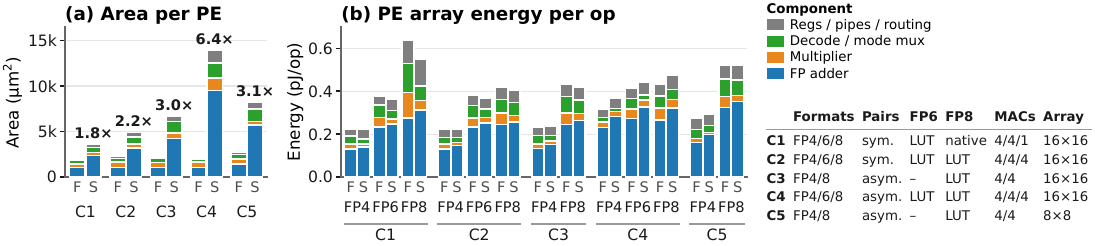}
    \caption{Fused (F) vs. separate (S) PE arrays C1–C5, broken down by component (TSMC 16 nm, 500 MHz). (a) Area per PE position, where S counts all per-pair arrays and the label above each pair is the S/F ratio. (b) array energy per op for a matrix multiplication. In the table, symmetric configs pair each format only with itself, asymmetric configs support every activation–weight pair, and MACs indicate the operations per PE per cycle for each listed format.}
    \label{fig:PE_area_power}
    \vspace{-1.25em}
\end{figure*}

We evaluate five generated configurations (C1--C5, Fig.~\ref{fig:PE_area_power}) that differ in their format set, pairing (symmetric or all activation-weight pairs), FP8 support (single precision or through the LUT) and array size. We measure TSMC 16nm area, and power at 500MHz, performance and accuracy using cycle-exact FireSim~\cite{karandikar2018firesim} simulator with a timing-accurate DDR3 model. We first compare the fused PE with per-pair datapaths, then break down the full accelerator and finally measure performance.

\begin{figure}
    \centering
    \includegraphics[width=1\linewidth]{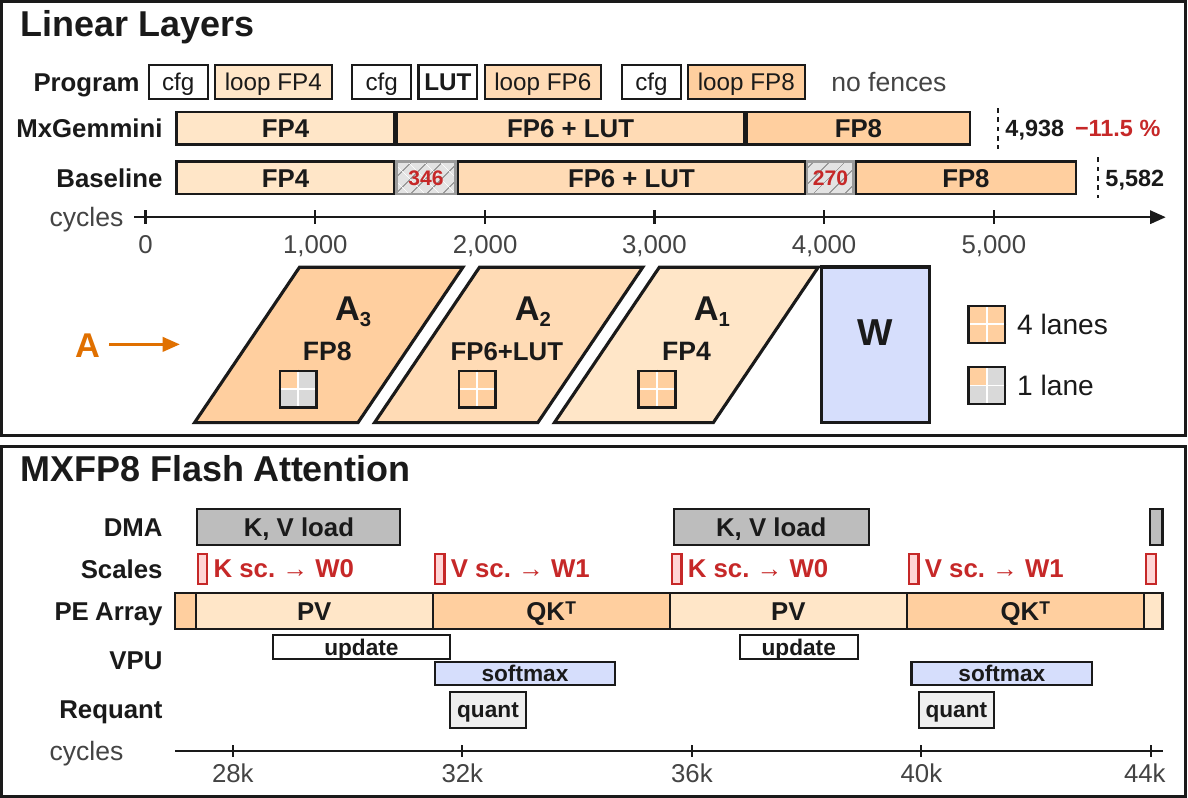}
    \caption{Instruction scheduling on MxGemmini. Top: one linear layer whose activation K-blocks switch from FP4 to FP6 with the LUT to FP8 against a stationary weight tile. Bottom: MXFP8 FlashAttention mapping.}
    \label{fig:scheduling}
    \vspace{-1em}
\end{figure}

\subsection{Fused PE Area and Energy}
\label{sec:eval-pe}
Figure~\ref{fig:PE_area_power} compares fused PE area against a baseline design that instantiates dedicated datapaths for each supported format pair. Fusion reduces the area per PE by 1.8-3.1$\times$ for the symmetric and two-format sets, and by 6.4$\times$ for C4, which supports all nine FP4, FP6, and FP8 pairs. The separate design replicates nine datapaths, while the fused PE shares one datapath and adds only mode-selection muxes and decode logic. Because the FP adder dominates PE area, sharing it across formats accounts for most of the savings. As a result, supporting all nine pairs adds little area overhead.

Fusing the datapaths comes with a small energy cost (Fig.~\ref{fig:PE_area_power}b). For LUT-based configurations, fused PEs stay within 5\% of the energy of separate PEs. For C4, the separate design uses 6–14\% more energy, as its nine datapaths add routing and idle power. The exception is single throuhgput FP8 in C1, which uses 17\% more energy because each product occupies a datapath sized for four. Using the LUT for FP8 avoids this penalty: C2 consumes 0.42 pJ/op, 35\% less than FP8 in C1 (0.64 pJ/op), while performing four times as many MACs per cycle for 14\% more PE area.


\subsection{MxGemmini Area and Power}

Table~\ref{tab:soc} shows that area and power are concentrated in the arithmetic units: PE-array and the accumulator. Across the 16$\times$16 configurations, the PE array accounts for 41–43\% of area but 70–79\% of power. The accumulator adds another 14–19\% of power, while occupying between 8-10\% of the area. The scratchpad occupies 27–29\% of area and uses only about 3\% of power.

The added MX hardware is modest in both area and power. LUT projection accounts for 6–8\% of area and about 1\% of power. The requantizer and scale memory account for 5–6\% of area and 2–3\% of power. Enabling the LUT path from C1 to C2 adds 9.6\% area and 5\% power, while increasing peak FP8 throughput from 256 to 1,024 MACs per cycle. This raises FP8 area efficiency by 3.6×. 

In the 8×8 C5 configuration, power falls to 205 mW. Since memory sizes are equal, the smaller PE array shifts the area balance: all non-PE blocks together account for about 80\% of total area.

\begin{table}[t]
\centering
\footnotesize
\setlength{\tabcolsep}{3pt}
\begin{tabular}{@{}p{1.8cm}rrrrr@{}}
\toprule
Block & C1 & C2 & C3 & C4\rlap{$^{*}$} & C5 \\
\midrule
PE array           & 521 / 281 & 591 / 307 & 604 / 365 & 579 / 406 & 177 / 114 \\
Accumulator        & 121 / 76  & 134 / 71  & 121 / 70  & 121 / 72  & 121 / 59  \\
LUT projection     &  73 / 3.4 & 101 / 4.4 & 100 / 4.3 & 105 / 4.7 &  87 / 3.5 \\
Scales\;\&\;Requant.  &  76 / 10  &  75 / 9.2 &  75 / 10  &  74 / 10  &  49 / 9.9 \\
Spad.\;\&\;DMA   & 369 / 12  & 372 / 11  & 370 / 13  & 370 / 12  & 348 / 9.4 \\
Control            & 114 / 9.5 & 124 / 9.4 & 123 / 9.6 & 123 / 9.6 & 120 / 10  \\
\midrule
Total              & 1274 / 392 & 1396 / 413 & 1393 / 472 & 1372 / 514 & 902 / 205 \\
\bottomrule
\end{tabular}
\vspace{2pt}
\caption{Area / average power by accelerator block. Each entry gives area (k$\mu$m$^2$) / power (mW), measured in TSMC 16\,nm at 500\,MHz. C1--C4 are 16$\times$16 arrays and C5 is 8$\times$8. Power is averaged over a matrix-multiplication kernel for each supported format pair. $^{*}$Design is not lane gated.}
\label{tab:soc}
\vspace{-1.5em}
\end{table}

\subsection{Performance}
\label{sec:eval-perf}

A 16$\times$16 array peaks at 0.26, 0.51 and 1.02~TOPS in its one-, two- and four-MAC modes at 500\,MHz. How close a workload gets to these peaks depends on how its precision changes and how well the other units keep the array fed. Fig.~\ref{fig:scheduling} shows both effects on FireSim.

\textbf{Format switching.} In the linear layer at the top of Fig.~\ref{fig:scheduling}, successive activation K-blocks use FP4, FP6 with the LUT, and FP8 while reusing the same stationary weight format. The program issues a configuration for each loop, including the LUT setting for FP6, without inserting fences. With a global configuration or fence, each format change requires the array to drain, and restart, costing 346 and 270 cycles. In MxGemmini, each instruction carries its format, so the next block can enter the array while the previous one is still in flight. The 128x1024 matrix multiplication shown in the figure completes in 11.5\% fewer cycles. The same mechanism keeps full-model linear layers near their ideal rate: MicroMix reaches 95–97\% of ideal speedup, while LUT projection achieves 93–99\% median utilization despite changing format at every 32-channel K-block (Sec.~\ref{sec:cases}).

\textbf{Attention Pipeline.} MXFP8 FlashAttention (Fig.~\ref{fig:scheduling}, bottom) alternates $QK^T$ and $PV$ operations on the array. After each $QK^T$, the vector unit computes softmax, and the requantizer converts the probabilities to MXFP8 for the next $PV$, after which the vector unit aplies the online rescaling update. These vector and requantization steps overlap with the PE-array operations, almost completely hiding their latency under tensor compute. Meanwhile, DMA prefetches the next K and V tiles, and double-buffered scale memory loads their scales into separate buffers. On a $16\times16$ MxGemmini, the end-to-end kernel for Llama-2-7B at a 2048-token context achieves 91\% PE-array utilization, while the steady state pipeline reaches 99.2\%. 

\begin{figure}
    \centering
    \includegraphics[width=\linewidth]{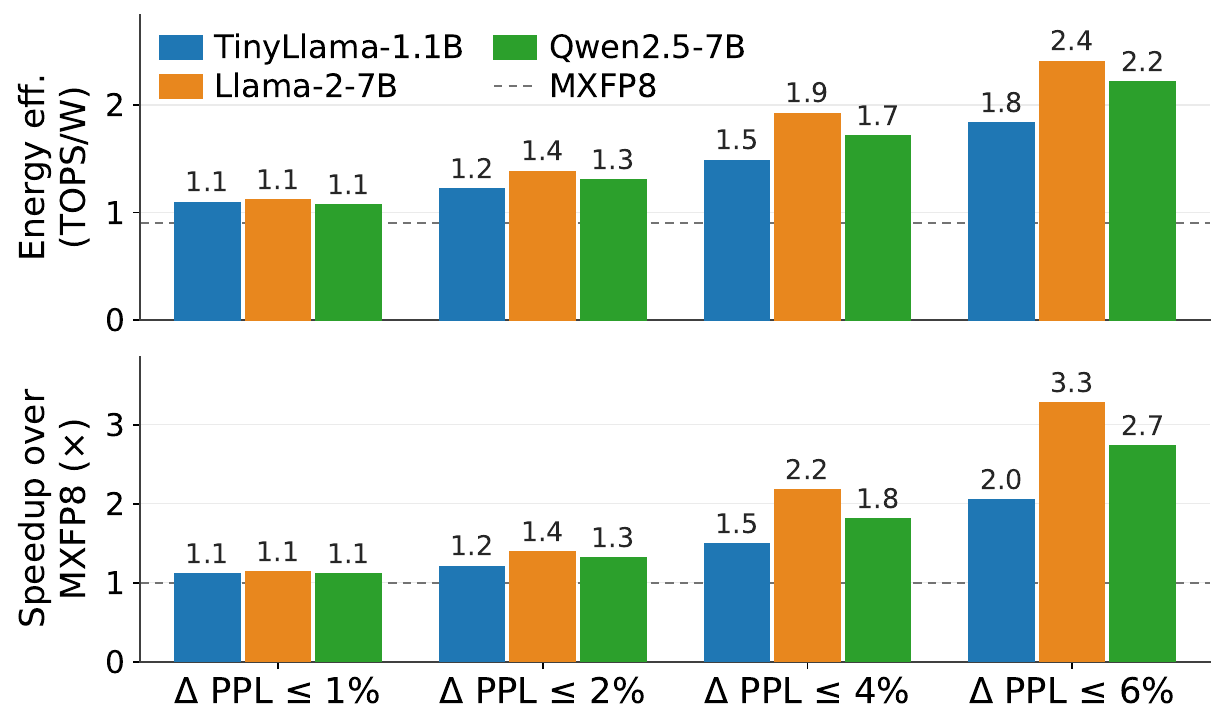}
    \caption{MicroMix Quantization (FP4+FP6+FP8) for all linear layers on a 16$\times$16 PE-array MxGemmini at a perplexity budget: (top) measured energy efficiency and (bottom) speedup over uniform MXFP8. MxGemmini reaches 95--97\% of the ideal speedup at full accelerator utilization.}
    \label{fig:micromix}
    \vspace{-1em}
\end{figure}

\section{Case Studies}
\label{sec:cases}

We use MxGemmini to evaluate three mixed-precision policies on TinyLlama-1.1B \cite{zhang2024tinyllama}, Llama-2-7B \cite{touvron2023llama2} and Qwen2.5-7B \cite{qwen2024qwen25}. We measure model perplexity on bit exact end-to-end GPU evaluation. Each policy runs on a 16$\times$16 accelerator in a single-accelerator SoC. The base case study shows that MicroMix, a state-of-the-art mixed-precision policy, runs efficiently on the fused array. Building on this baseline, we use MxGemmini to explore hardware–software co-design through two hardware-cost-aware policy refinements: LUT projection targets area efficiency, while configurable requantization targets energy efficiency. Together, these case studies show how MxGemmini can guide quantization-policy improvements in light of hardware costs.

\subsection{Base Case: MicroMix on MxGemmini}

MicroMix~\cite{liu2026micromix} groups activation channels by precision and reorders them so channels using the same format can be processed in regular blocks. This organization lets linear layers use MXFP4, MXFP6 and MXFP8 efficiently as the precision mix, and therefore the operating throughput changes across perplexity budgets. Across TinyLlama, Llama-2 and Qwen2.5, the measured linear-layer throughput remains at least 95--97\% of the ideal speedup at each evaluated budget (Fig.~\ref{fig:micromix}), including across mode switches. At a 6\% perplexity budget, the MxGemmini accelerator reaches 1.8, 2.4 and 2.2~TOPS/W, respectively, which is 2.0--2.7$\times$ the energy efficiency of uniform MXFP8. 




\subsection{Case Study 1: LUT Projection for Area Efficiency}

MicroMix requires a PE that supports MXFP4, MXFP6, MXFP8, and mixed-format pairs. To explore a lower-area design point, we use MxGemmini to keep activations in MXFP8 and encode selected weight tiles through a lookup table (LUT). For each perplexity budget, we rank weight tiles by quantization sensitivity and store the least sensitive tiles as 4-bit indices into 16-entry MXFP8 codebooks. With MXFP8 activations, LUT-encoded tiles run in a dual mode at twice the native MXFP8 rate. The weight format changes between LUT and native MXFP8 at each 32-channel K-block, so a linear layer can contain many format transitions. MxGemmini carries the format and LUT configuration with each instruction, allowing these transitions without pipeline drains. The array consequently sustains 93--99\% median utilization across models and budgets.

\begin{figure}
    \centering
    \includegraphics[width=1\linewidth]{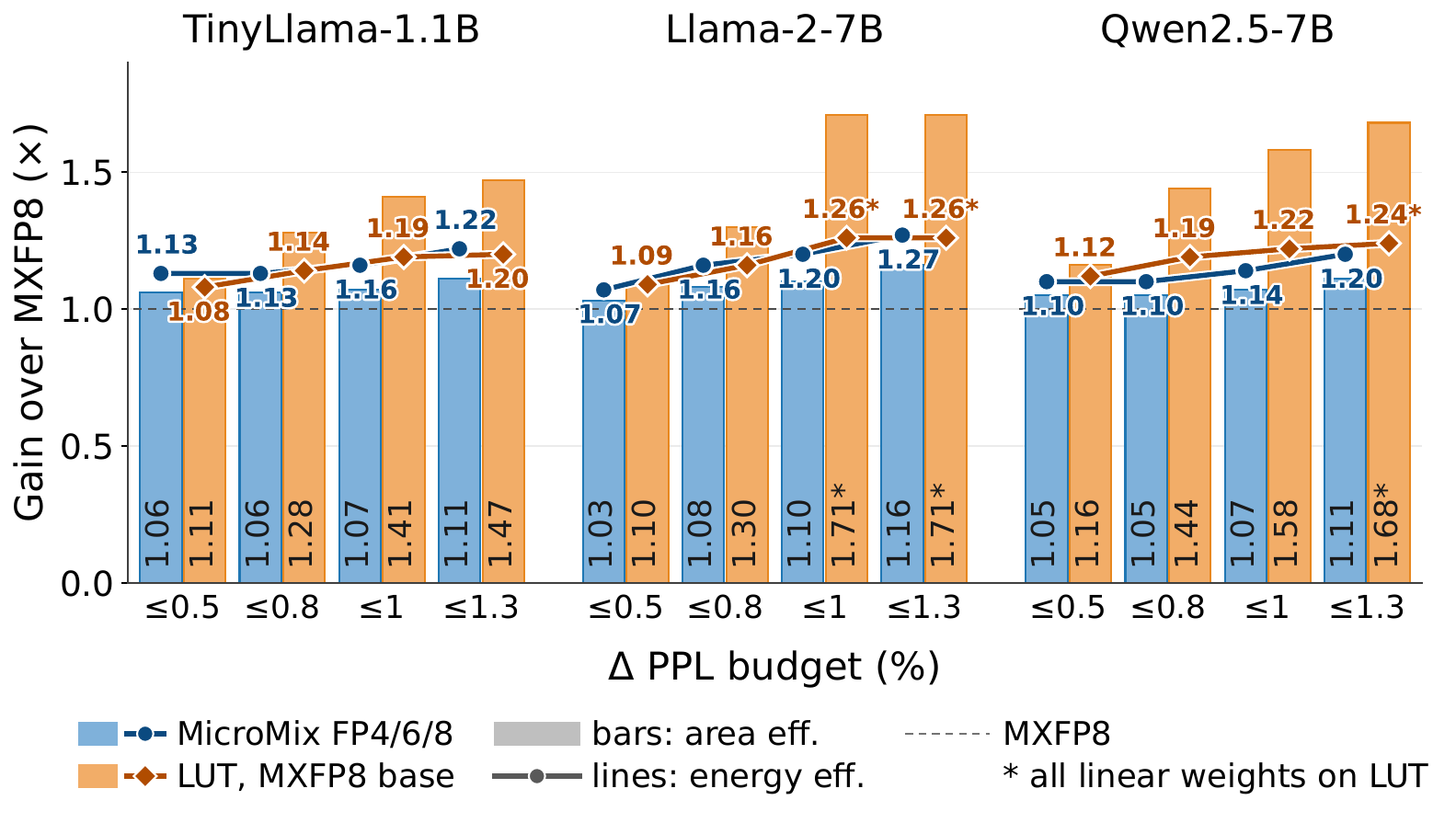}
    \caption{LUT-backed weights vs.\ MicroMix (FP4+FP6+FP8) on a 16$\times$16 PE-array MxGemmini at matched perplexity increase: energy and area efficiency, with labels giving the gain over uniform MXFP8. }
    \label{fig:lut}
    \vspace{-1.5em}
\end{figure}

At matching perplexity budgets, LUT projection keeps energy efficiency within -4\% to +8\% of MicroMix across the three models (Fig.~\ref{fig:lut}, lines), and delivers 1.08--1.26$\times$ the energy efficiency of uniform MXFP8. Its area-efficiency gain over MicroMix has two sources: the simpler PE reduces area, while the LUT encoding preserves more accuracy than MXFP4 or MXFP6, allowing more tiles to run at the dual-mode rate within each budget. LUT projection achieves 1.20--1.37$\times$ MicroMix's area efficiency at a 0.8\% budget and 1.32--1.56$\times$ at 1--1.3\%. At the tightest budget (0.5\%), fewer tiles can use the LUT, so the gain over MicroMix is 1.05--1.10$\times$.

\subsection{Case Study 2: Configurable Scale-Format for Energy Efficiency}

\begin{figure}[t]
  \centering
  \includegraphics[width=\linewidth]{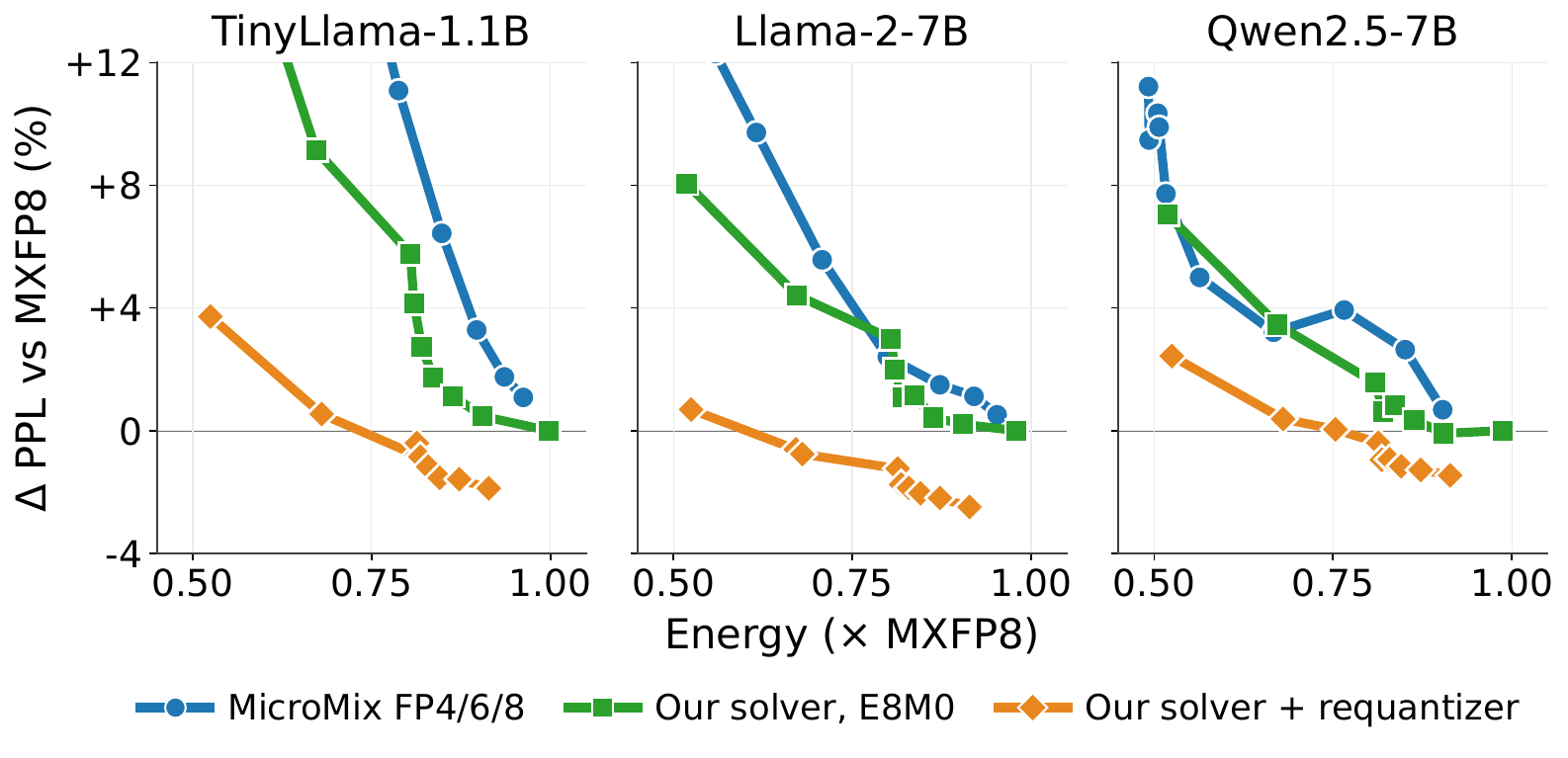}
  \caption{Perplexity increase vs.\ energy (relative to uniform MXFP8). The configurable requantizer selects a cale format per layer, the E8M0 solver uses the same allocation with E8M0 scales, and MicroMix is the policy of Fig.~\ref{fig:micromix}. At the same energy, the configurable requantizer reaches the lowest perplexity.}
  \label{fig:requant}
  \vspace{-1.5em}
\end{figure} 

MicroMix assigns element formats based on activation magnitude, without accounting for their hardware energy costs, and uses E8M0 scales for all MX operands. Because E8M0 scales are powers of two, a block's maximum  element can fall up to one binade below element format's upper range. We use MxGemmini to jointly optimize element and scale factor formats.

We build a solver that minimizes perplexity under a system energy budget, estimating per-layer format sensitivity through KL-divergence probes, and format-specific energy from measured PE-mode energy scaled by its FireSim utilization. The solver assigns element formats every two tiles, enabling frequent within-layer precision switching without pipeline drains. The solver also selects a scale format for each layer: E8M0, or one of two new 8-bit formats, E5M3 and E4M4. The latter formats use mantissa bits for finer-grained scaling, while a per-layer exponent base preserves dynamic range from reduced exponent allocation. An instruction sets the selected scale format to the requantizer, allowing adjacent layers to use different formats without increasing the 8-bit scale storage width.



Finer scaling reduces quantization error, allowing more tiles to use energy-efficient FP4 and FP6 modes. Fig.~\ref{fig:requant} shows lower perplexity across all energy budgets and three models. At 0.68$\times$
MXFP8 energy, perplexity decreases by 7.7\%, 4.9\%, and 2.9\% relative to E8M0 scaling, and by 19.2\%, 7.1\%, and 2.8\% relative to MicroMix, for TinyLlama, Llama-2, and Qwen2.5, respectively. At 0.52$\times$
energy, improvements over E8M0 reach 13.4\%, 6.7\%, and 4.2\%. Configurable requantization also matches MXFP8 perplexity at 0.6--0.75$\times$ its energy and reduces perplexity by 1.5--2.5\% at 0.91$\times$ energy. The additional scale arithmetic, mantissa multiplier, exponent-base registers, and control logic occupy less than 1\% of accelerator area, with their power included in the results.

\section{Conclusion}
We present MxGemmini, an open-source generator of multi-format MX systolic accelerators for hardware–software co-design of mixed-precision LLM inference. Its fused PE supports all 25 MXFP4/6/8 activation–weight pairings through shared arithmetic, reducing PE area by 1.8–6.4× compared to dedicated datapaths for each pair. Generated accelerators sustain 93–99\% utilization on linear layers and 91\% end-to-end utilization on MXFP8 FlashAttention. Per-instruction precision state enables format and LUT configuration changes without incurring pipeline drains, reduced mixed-precision linear-layer latency by 11.5\%. We demonstrate MxGemmini's hardware-software co-design capabilities using MicroMix as a baseline, achieving  95–97\% of its ideal speedup on the fused array. Building on this baseline, we further optimize hardware efficiency through two refinements. First, LUT projection enables switching weight formats at every K-block, improving area efficiency by up to 1.56$\times$. Second, combining energy-aware fine-grained precision allocation policies with configurable per-layer scale formats via the configurable requantizer reduces perplexity by up to 19\% at equal energy and matches MXFP8 perplexity at 0.6-0.75$\times$ its energy. 


\section{Content Generated by AI}

We used Claude Opus~5.5, Claude Fable~5.1, and GPT-6.1-Sol, through tools including Claude Code and Codex to assist with framework development, data-processing scripts, and manuscript editing. The authors drafted the figures, used LLMs to refine them, and manually edited the final versions.

\section{Acknowledgments}
This research was supported by the NSF CAREER
award CCF-2238346, NSF POSE award 2303735 and by the Specialized Computing Ecosystems (SLICE) Lab industrial sponsors and affiliates. This project is also funded by the Microelectronics Commons Program, a DoW initiative. Distribution Statement A: Approved for public release. Distribution is unlimited. The views and conclusions contained in this document are those of the authors and should not be interpreted as representing the official policies, either expressed or implied, of the U.S. Government.

\end{document}